\documentclass[10pt, conference]{IEEEtran}
\IEEEoverridecommandlockouts

\usepackage{cite}
\usepackage{layout}
\usepackage{amsmath,amssymb,amsfonts}
\usepackage{algorithmic}
\usepackage{graphicx}
\usepackage{textcomp}
\usepackage{xcolor}
\usepackage{url}
\usepackage{svg}
\usepackage{graphicx}
\usepackage{subcaption}
\usepackage{xurl}
\def\BibTeX{{\rm B\kern-.05em{\sc i\kern-.025em b}\kern-.08em
    T\kern-.1667em\lower.7ex\hbox{E}\kern-.125emX}}
\begin{document}

\title{Design and Implementation of a Channel-Emulated ISAC Testbed for 6G Algorithm Performance Assessment\\

\thanks{This work, conducted within the Advanced Digitalization program at the WiTECH Centre (DisCourSe and AutOTA project), has been financed by VINNOVA, and Chalmers, Ericsson, Qamcom, RISE, SAAB, Volvo Cars, UniqueSec, Icomera, and Bluetest in Sweden.}
}

\author{
\IEEEauthorblockN{
Amritha Rajan$^{* \dagger}$,
Kristian Karlsson$^{*}$,
Tommy Svensson$^{\dagger}$
}

\IEEEauthorblockA{$^{*}$RISE Research Institutes of Sweden, Safety and Transport, Borås, Sweden}

\IEEEauthorblockA{$^{\dagger}$Chalmers University of Technology, Department of Electrical Engineering, Gothenburg, Sweden\\
amritha.rajan@ri.se}
}
\maketitle
\begin{abstract}
Integrated sensing and communication is an important enabler for 6G mobile communication  systems, offering efficient co-use of wireless resources and hardware for simultaneous communication and sensing. This paper presents a hybrid integrated sensing and communication testbed that utilizes the principles of an existing channel emulator-based over-the-air testing framework by integrating a simulation-driven scenario and physically consistent channel model with a hardware signal path. Unlike previous testbeds/channel models that lack sensing target models or focus solely on communication, we propose a testbed that jointly models communication and sensing channels in a geometry-based manner. The platform operates across the sub-6 GHz band relevant to 6G standardization. The testbed is demonstrated using a representative scenario featuring a bistatic configuration with a dedicated transmitter and receiver base station, a set of scattering clusters modeling the environment and a single moving point target characterized by its velocity, direction and continuous trajectory. To enable sensing functionality, a simplified yet temporally consistent channel model is employed. The geometry of the clusters and target is defined within a common coordinate frame, allowing Doppler and angular parameters to evolve coherently with the target's motion. This ensures the physical consistency of the propagation environment and provides a reliable basis for evaluating integrated sensing and communication detection algorithms. 
\end{abstract}


\section{Introduction}
Integrated sensing and communication (ISAC) is expected to play an important role in 6G (sixth generation) mobile communication systems by enabling the joint use of communication and sensing functionalities, thereby improving spectrum efficiency and reducing costs by reusing hardware and sites\cite{isac_intro}. Recent research efforts have demonstrated the potential of ISAC to support applications such as high-precision positioning, accurate environmental mapping and target detection in parallel with communication services \cite{6gvision}.

To enable realistic evaluation of such systems, several experimental platforms have been proposed. In particular, a recent channel emulator (CE)-based over-the-air (OTA) testbed demonstrated the feasibility of jointly emulating sensing and communication channels, including Doppler and delay effects, using a unified hardware setup \cite{wang_cetestbed}. This platform enables joint communication and sensing evaluation and shows promising results in reproducing target range and velocity characteristics. However, it does not consider geometrically consistent channel modeling or realistic spatial propagation effects.

To address this, a hybrid ISAC testbed is proposed that applies the principles of the setup described in \cite{wang_cetestbed} to a simulation-driven scenario and channel model with a hardware signal path, enabling more realistic representation of the sensing environment and target dynamics.
Existing testbeds or channel models often focus on communication performance and sometimes lack a clear representation of sensing targets and their characteristics \cite{3gpp_cm_std,cm_upto100_3gpp}. In many cases, they are also limited to monostatic configurations and neglect effects such as angle-dependent Doppler and asymmetric propagation paths \cite{zeng_monostaticisac,li_isacbsmonostatic}. The platform proposed in this paper jointly models communication and sensing channels in a physically consistent and geometrically grounded way.

The testbed operates in FR1 (sub-6 GHz) enabling the evaluation of ISAC performance in a band of practical relevance to 6G standardization \cite{6gvision,cm_upto100_3gpp,taghavi_monostaticisac_6GHz}. The focus of the paper is validation of a proof-of-concept channel-emulator-based script driven hardware-in-the-loop platform that serves as a foundation for the development of a complete end-to-end ISAC testbed in future work. Validation is demonstrated in MATLAB using a bistatic scenario with a dedicated transmitter and receiver base station, a controlled number of scattering clusters representing the surrounding environment and a single moving point target.
The target is modeled as a point object characterized by a single reflection center, a defined velocity, direction of motion and continuous trajectory over time. This abstraction is physically motivated and well-suited to ISAC signal processing, as it allows the system to estimate the Doppler shift (radial velocity) and delay (which links to range) 
\cite{summary_meeting3gpp_isaccm}.
To validate the proposed testbed, a simple channel model with temporal consistency is employed. Rather than generating independent channel snapshots, the surrounding clusters are allowed to undergo small, controlled movements between snapshots, ensuring that the spatial and temporal evolution of the channel remains physically realistic across the observation window. This property is particularly important for sensing applications, where coherent processing across multiple snapshots is required for reliable target tracking and Doppler estimation \cite{infineon_radar_sigproc}.
The surrounding environment is modelled through a limited number of clusters, balancing physical consistency with computational tractability. The geometry of the scene is explicitly accounted for, with cluster positions and target trajectory defined in a shared coordinate frame. This geometric grounding ensures that the delay, Doppler, and angular parameters of each channel path evolve consistently as the target moves, providing a reliable foundation for evaluating ISAC detection and estimation performance \cite{liu_3gppisaccm}. This hybrid simulation-hardware testbed bridges the gap between purely simulated ISAC evaluations and OTA testbeds, combining a geometric channel model with hardware signal propagation.

\section{Theory}
This section outlines the system model, covering the scenario geometry in Fig.\ref{fig:scenariogeometry} and the mathematical formulation used in the testbed.

\subsection{Simulation scenario}

The base stations are placed 100 m apart where the transmitting base station is placed at (0, 0, 10) m and the receiving base station is placed at (100, 0, 12) m. The target is moving from (40, 20, 1.5) m to (60, -20, 1.5) m at a speed of 8 km/h. The target begins its trajectory by moving towards the line-of-sight (LoS) between the base stations and subsequently moves away, thereby capturing both positive and negative Doppler shifts. The scattering clusters are randomly distributed within the scenario to represent environmental scattering and reflections from the environment. To study the scattering and reflections, 6 clusters have been implemented each having three ray reflection points. The simulation spans approximately 20 seconds, referred to as scenario time in this paper, over 10025 discrete time steps, resulting in a time resolution of $\Delta t \approx 2$ ms, which corresponds to approximately 500 samples/s. For a target moving at $8~\mathrm{km/h}$ ($2.22~\mathrm{m/s}$), the maximum Doppler shift is $f_{D,\max} = {v f_c}/{c} \approx 43.8~\mathrm{Hz}$, corresponding to a coherence time $T_c \approx {1}/{f_{D,\max}} \approx 23~\mathrm{ms}$~\cite{Goldsmith}. Therefore, a channel update rate of at least $2 f_{D,\max} \approx 88~\text{samples/s}$ is required to represent the Doppler evolution without aliasing; the chosen $500~\text{samples/s}$ exceeds this, so that each snapshot constitutes a quasi-static realization of the propagation environment. The system operates over a frequency range of 5.9 to 5.94 GHz, with an overall bandwidth of 40 MHz, which determines the delay resolution of the channel. Together, the chosen temporal and frequency discretizations enable an accurate representation of both the time evolution and multipath structure of the channel. The parameters are derived from the 3GPP TR 38.901 channel model study and are adapted to represent realistic deployment conditions, without strictly adhering to the standard reference configurations \cite{cm_upto100_3gpp}.

\begin{figure}[t]
    \centering
    \includegraphics[width=0.8\linewidth]{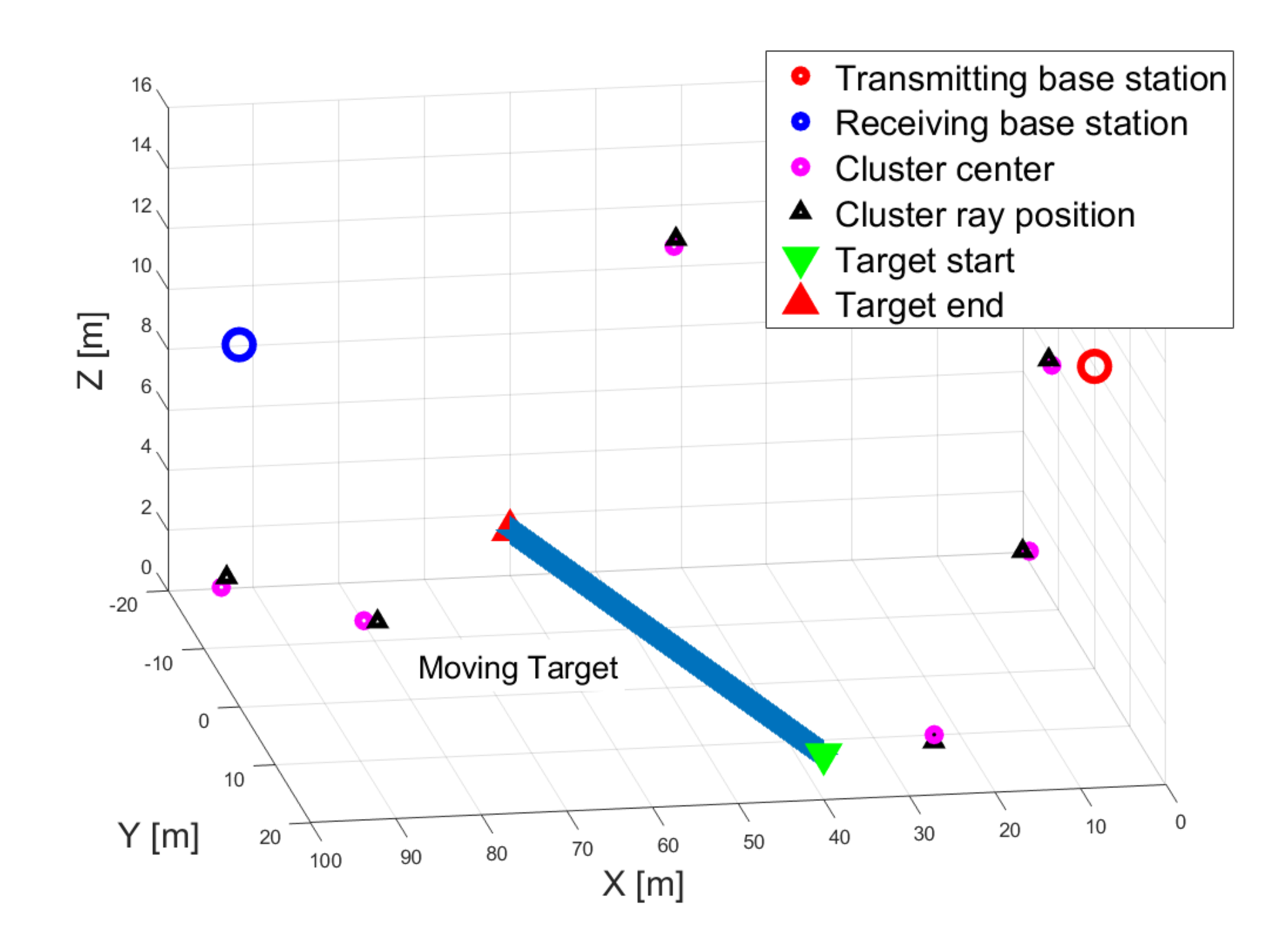}
     \caption{3D Scenario geometry for MATLAB simulation of the proposed ISAC testbed.}
  \label{fig:scenariogeometry}
 \end{figure}

Figure \ref{fig:scenariogeometry} shows the scenario geometry used for the MATLAB simulation to evaluate the testbed.
\\

The following components of the scenario geometry have been implemented in MATLAB and are described in the subsequent subsections.

\subsection{Target}
 In this paper, a simplified target model is adopted for clarity and controlled evaluation. The objective is not to achieve maximum target realism, but to define a tractable and reproducible model that can be consistently implemented in both simulations and the physical testbed for performance assessment. The target is modeled as a single-bounce scatterer characterized by its position, velocity, direction and a single dominant reflection center, evolving along a predefined trajectory. The incident wave undergoes a single scattering interaction before propagating to the receiver.
The target is tracked continuously over time, resulting in deterministic variations in delay, Doppler and angle-of-arrival parameters. This approach ensures temporal consistency and facilitates repeatable evaluation of ISAC sensing performance. Using a single-point dynamic target serves as an effective baseline configuration, providing a predictable Doppler evolution and a clear foundation for subsequent extensions toward more complex and realistic target models \cite{summary_meeting3gpp_isaccm}.

As this study is a proof-of-concept validation, the target's electric field has been amplified by a configurable scaling factor to improve its detectability. The scaled electric field strength is analyzed as a function of signal-to-clutter ratio (SCR) in the results to understand how the target's visibility changes with the scaling factor.

\subsection{Clusters}
 In a geometry-based stochastic model (GBSM), scatterers are grouped into clusters based on their propagation characteristics and placed in simple geometries around the transmitter and receiver \cite{liu_3gppisaccm,cm_upto100_3gpp}. The clusters are designed by setting the number of rays and their 3D positions. The model starts with a cluster center (x, y, z) and adds a small random offset to each ray, which is scaled by a cluster-spread. The rays are randomly distributed around the cluster center, rather than originating from a single point, giving the model its stochastic character. Each ray is assigned a complex coefficient with a random real and imaginary part, to capture the amplitude and phase of the reflection to model the stochastic nature of the multipath channel. The coefficients are normalized to maintain a consistent scale across realizations and to prevent any single path from dominating the response. This normalization affects only the relative amplitudes and does not correspond to physical reflection properties.
The electric field of the rays is then calculated and modified by the reflection coefficient, changing both the amplitude and phase of the electric field.

\subsection{Base station}
The example scenario implements a bi-static setup with a single transmitter and a single receiver base station. The base stations are stationary. The electric fields arriving at the receiver are superimposed to calculate the total electric field. 
%The superposition of multiple electric fields from different rays with different delays and phases creates the multipath channel. 

\subsection{Channel model}

 The proposed channel model takes elements of GBSMs, where the large-scale scene geometry, including the base station positions, target trajectory and cluster layout, is deterministically defined, and the locations of scatterers, reflection or diffraction points are defined using stochastic processes \cite{liu_3gppisaccm,cm_upto100_3gpp}. The channel coefficients are then derived by summing the signal contributions from these points, following ray-based propagation. The small-scale cluster movements incorporate a stochastic component to capture realistic spatial variability and maintain temporal consistency of the channel across snapshots. 
The ray interactions between the moving point target and its surrounding clusters are explicitly controlled and tracked over time. 

As the target moves along its trajectory in steps, the reflected rays from each cluster are updated at each snapshot, ensuring that the delay and Doppler parameters evolve throughout the observation window. This gives control over the propagation geometry and avoids statistical approximations that arise in purely stochastic models, making it well suited for ISAC evaluation.

The geometry-based channel model is implemented in MATLAB together with the example scenario and used to generate complex baseband data capturing the time varying channel response, including delay and Doppler characteristics of the moving target and its surrounding environment. This complex data is then played through a Spirent Vertex CE \cite{spirent_vertex}, which injects the simulated channel into a hardware signal path introducing some real-world complexities in the system such as RF impairments, timing inaccuracies and non-ideal propagation behaviour.

\subsection{I/Q playback}

The simulated scenario is saved into a complex valued data baseband file that includes the frequency vector, time samples, and channel transfer function. To meet the CE hardware constraints, the channel is approximated using 24 discrete delay taps, corresponding to the maximum number of components supported by the hardware \cite{spirent_vertex}. This reduction is achieved using the inverse chirp z-transform (ICZT), following the approach in \cite{kristian_cepaper}, while also limits the channel to a smaller and more relevant delay window. The delay window is selected such that the minimum emulated delay occurs just before the LoS component, while the maximum delay ensures sufficient energy preservation. This removes unnecessary pre-LoS components and optimizes CE resource usage.
The reduced channel is converted into an I/Q data file, which is sampled at 10000 samples per second to meet the minimum sampling requirement of the Spirent Vertex CE, and loaded onto the CE for playback. As this rate exceeds the channel's Doppler bandwidth ($\approx 88~\mathrm{samples/s}$), upsampling preserves temporal information and avoids aliasing; spectral resolution is instead set by the spectrum analyzer. Finally, the power of the generated I/Q data is verified against the original simulation to ensure consistency.

\subsection{Delay}
\label{sec:delayeq}
The theoretical delay at a scenario time $t$, is calculated from the bistatic propagation geometry, where the total path length is given by the sum of the transmitter–target and target–receiver distances, as \cite{skolnik_radar}:

\begin{equation}
    \tau(t) = \frac{|r_{Tx} - r(t)| + |r_{Rx} - r(t)|}{c}
    \label{eq:delay}
\end{equation}
where $r_{Tx}$  and $r_{Rx}$  are the positions of the transmitting and receiving base station, respectively, $r(t)$  is the position of the target and  $c$ is the speed of light.

The channel transfer function is written as:
\begin{equation}
    H(t, f)
    \label{eq:CTF}
\end{equation}
 where $t$ denotes the scenario time and $f$ denotes the frequency.\\\\
 The power delay profile, $P(\tau)$ is obtained by taking the Inverse Fast Fourier Transform (IFFT) of \eqref{eq:CTF} in \eqref{eq:PDP} and converting the magnitude to decibels\cite{ahlin_wirelesscommtextbook}. 
% This can also be obtained by using the ICZT. 
The equation for the power delay profile is written as:
 
\begin{equation}
    P(\tau) = 20 \cdot \log_{10}\left(| \text{IFFT}\{H(t,f)\} |\right)
    \label{eq:PDP}
\end{equation}
The delay axis is represented in \eqref{eq:delay_vec}, where $\tau$ is the delay vector with $N$ uniformly spaced frequency points, $\Delta\tau$ is the delay resolution, represented in \eqref{eq:delay_res}, $\tau_{max}$ in \eqref{eq:taumax} is the maximum resolvable delay, $\Delta f$ is the frequency resolution, and $ f_1$ and $f_2$ in \eqref{eq:deltaf} are the first and second frequency points respectively. The equations are listed as follows:
\begin{equation}
    \tau = \{0, \Delta\tau, 2\Delta\tau, \ldots, \tau_{max}\}
    \label{eq:delay_vec}
\end{equation}
\begin{equation}
    \Delta\tau = \frac{\tau_{max}}{N-1}
    \label{eq:delay_res}
\end{equation}
\begin{equation}
    \tau_{max} = \frac{1}{\Delta f}
    \label{eq:taumax}
\end{equation}
\begin{equation}
    \Delta f = f_2 - f_1
    \label{eq:deltaf}
\end{equation}

\subsection{Doppler shift}
\label{sec:dopplereq}
The theoretical Doppler shift can be calculated for a bistatic system (one-way link) as \cite{skolnik_radar}:
\begin{equation}
f_D(t) = \frac{f_c \, v_r(t)\, \big(\cos(\theta_t(t)) + \cos(\theta_r(t))\big)}{c}
\label{eq:doppler}
\end{equation}

where $f_c$ is the carrier frequency and $v_r(t)$ is the time-varying radial velocity. The bistatic Doppler is composed of two contributions: one from the transmitter–target geometry and one from the receiver–target geometry \cite{skolnik_radar}. As the target moves, both angles vary continuously, resulting in a time-varying Doppler frequency. The time-varying angles between the target velocity vector and the transmitter and receiver are represented as $\theta_t(t)$ and $\theta_r(t)$, respectively. The angles are defined in both the horizontal and vertical planes to account for the 3D geometry of the scenario.\textbf{}

The Doppler–time profile, $S_k(f_D, t)$ is computed by applying a Short-Time Fourier Transform (STFT), as shown in (\ref{eq:stft}), to each frequency bin of the channel $H(t,f)$ along the scenario time axis \cite{ahlin_wirelesscommtextbook}:
\begin{equation}
S_k(f_D, t) = \mathrm{STFT}\{H_k(t, f)\}
\label{eq:stft}
\end{equation}

where the channel transfer function $H$ is sampled at $N_f$ discrete frequency points spanning the signal bandwidth. Each frequency bin $k$ represents the complex channel response at a carrier frequency $f_k$, capturing both the amplitude and phase of the received signal as a function of time.
The resulting power spectrum is summed across all frequency bins to obtain the total Doppler power $P_{\text{sum}}(f_D,t)$ as \cite{richards_radarsigproc}:
\begin{equation}
P_{\text{sum}}(f_D,t) = \sum_{k=1}^{N_f} \left| S_k(f_D,t) \right|^2
\label{eq:power_sum}
\end{equation}
This is then converted into decibels and normalized to its peak value as follows: 
\begin{equation}
\begin{split}
P_{\mathrm{dB}}(f_D,t) &= 10 \log_{10}\big(P_{\text{sum}}(f_D,t)\big) \\
&\quad - \max \left(10 \log_{10}\big(P_{\text{sum}}(f_D,t)\big)\right)
\end{split}
\label{eq:power_db}
\end{equation}

This normalization highlights the Doppler characteristics of the moving target over time. The frequency-domain averaging improves the signal-to-noise ratio (SNR) and enhances Doppler features that are consistent across the bandwidth, while suppressing noise and frequency-selective components \cite{richards_radarsigproc}.

\section{Measurement setup}

To validate the proposed hybrid ISAC testbed, a measurement setup was configured to capture the delay as presented in subsection \ref{delaymeasurement} and Doppler characteristics as presented in subsection \ref{dopplermeas}. 

\subsection{Delay verification}
\label{delaymeasurement}
\begin{figure}[h]
    \centering
    \includegraphics[width=0.8\columnwidth]{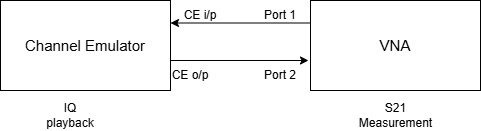}
    \caption{VNA-based measurement setup for delay estimation.}
  \label{fig:cedelay}
\end{figure}

The delay-domain channel response, in the measurement setup in Fig. \ref{fig:cedelay}, was obtained from the measured transmission coefficient as:

\begin{equation}
H(t,f) = S_{21}(f,t)
\label{eq:s21}
\end{equation}

where $S_{21}(f,t)$ is the complex transmission coefficient measured by a Vector Network Analyzer (VNA) at a time index $t$. The measurements were carried out over 400 sweeps, with 101 frequency points per sweep. Of these, around 140 sweeps account for 1 scenario duration (approximately 20 seconds) and are included in the results. The frequency range of the measurements spanned 5.9 to 5.94 GHz.

The frequency-domain data was then transformed into the delay domain using the ICZT, yielding the channel impulse response as:

\begin{equation}
h(\tau,t) = \mathrm{ICZT}\{S_{21}(f,t)\}
\label{eq:iczt}
\end{equation}

Here, $h(\tau,t)$ represents the channel impulse response as a function of delay $\tau$ and time $t$, corresponding to the power delay profile evolution over the scenario duration. The ICZT is preferred over the conventional IFFT as it avoids the need for zero-padding and provides improved delay resolution given the limited number of frequency samples.

\subsection{Doppler measurement}
\label{dopplermeas}
\begin{figure}[h]
    \centering
    \includegraphics[width=0.8\columnwidth]{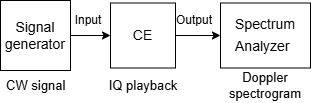}
    \caption{Spectrum analyzer-based measurement setup for Doppler shift estimation.}
  \label{fig:cedoppler}
\end{figure}

The Doppler characteristics were captured using a spectrum analyzer centered at the carrier frequency of 5.92 GHz, as in Fig. \ref{fig:cedoppler}. The spectrum analyzer span was set to 2 kHz with 1001 frequency points. The span was low enough to resolve the emulated Doppler shifts. By capturing a spectrum analyzer spectrogram, $P(f_D,t)$, the Doppler shifts could be visualized clearly.

\section{Results}
This section presents results validating the proposed testbed. Measured delay and Doppler were analyzed and compared with their theoretical and simulated counterparts.

\begin{figure}[h]
    \centering
    \begin{subfigure}{0.48\textwidth}
        \centering
        \includegraphics[width=0.8\textwidth]{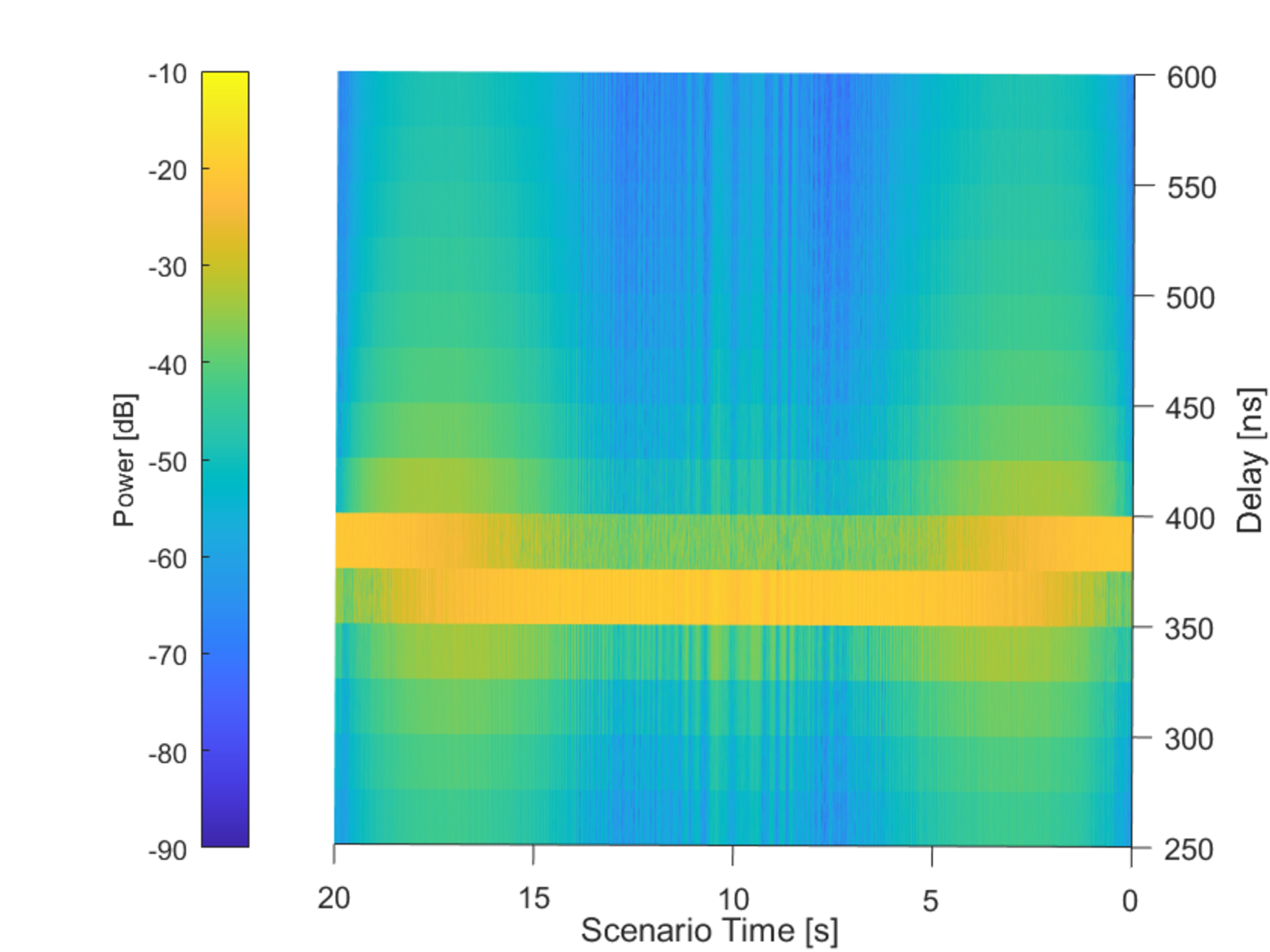}
        \caption{Simulated power delay profile.}
        \label{fig:simdelay}
    \end{subfigure}
    \hfill
    \begin{subfigure}{0.48\textwidth}
        \centering
        \includegraphics[width=0.8\textwidth]{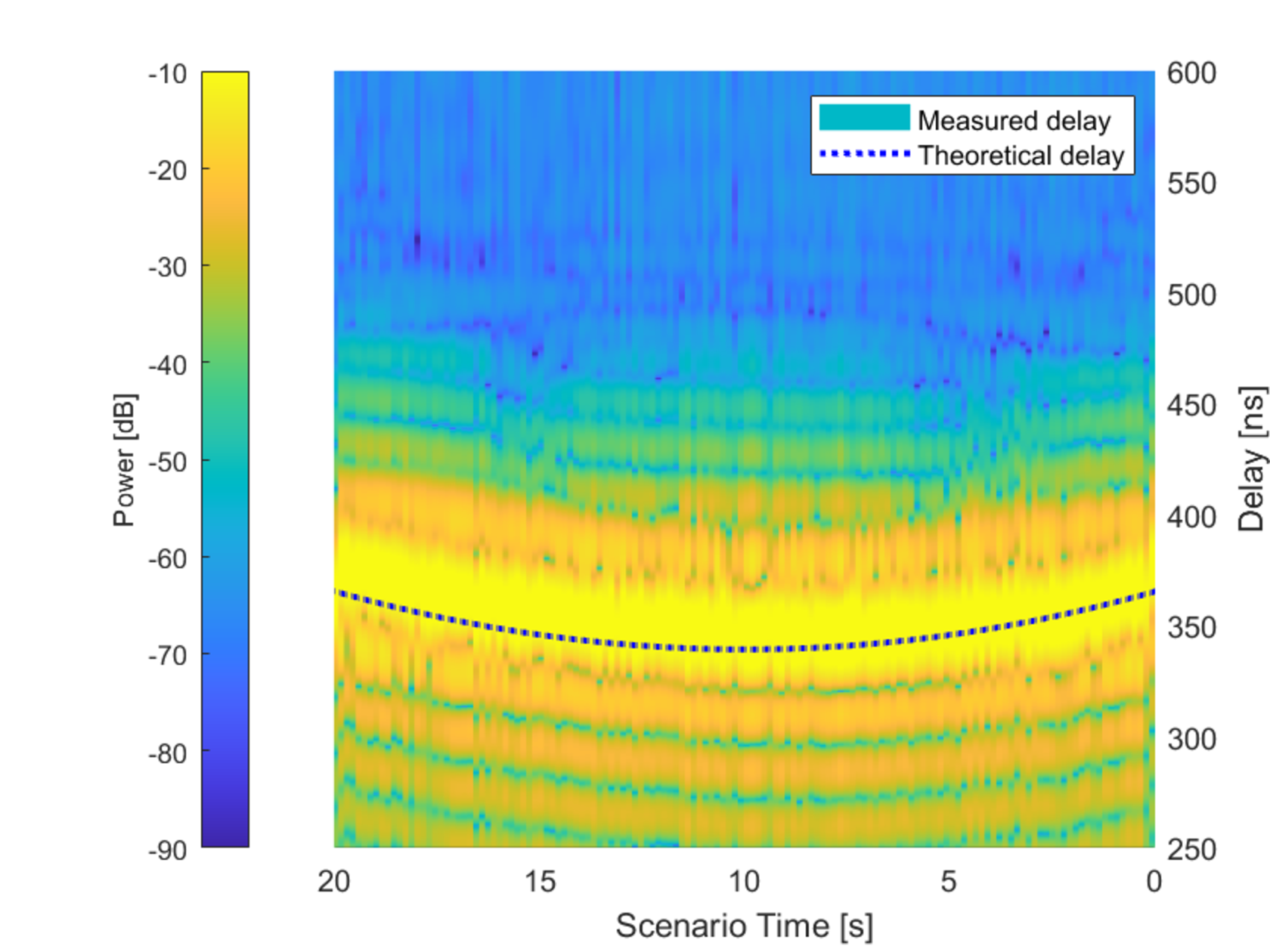}
        \caption{Measured power delay profile.}
         \label{fig:measdelay}
    \end{subfigure}
    \caption{Power delay profile as a function of scenario time for the bistatic channel emulation.}
    \label{fig:delay}
\end{figure}

Fig. \ref{fig:delay} illustrates the target evolution in the delay domain for the simulated and measured channel responses. The LoS component appears at the minimum delay, slightly above 350 ns, in Fig.  \ref{fig:simdelay}. Static environmental clusters are visible as nearly constant-delay traces, whereas the moving target produces a continuously varying delay trajectory. As the target approaches the LoS between the transmitter and receiver, its delay decreases and converges toward the LoS delay, making it more difficult to distinguish from the LoS. As the target moves away from the LoS, the delay increases again and the target reflection becomes more clearly separable. The target reflection magnitude was scaled for clarity, allowing the target-induced path to remain distinguishable from the dominant LoS component.
 Fig. \ref{fig:measdelay} compares the target delay estimated from the measured channel response using an ICZT with the theoretical delay calculated from the scenario geometry. The close agreement between the two trajectories validates the geometric consistency of the proposed testbed and demonstrates that the measured channel reproduces the expected target evolution.

\begin{figure}[ht]
    \centering
    \begin{subfigure}{0.48\textwidth}
        \centering
        \includegraphics[width=0.8\textwidth]{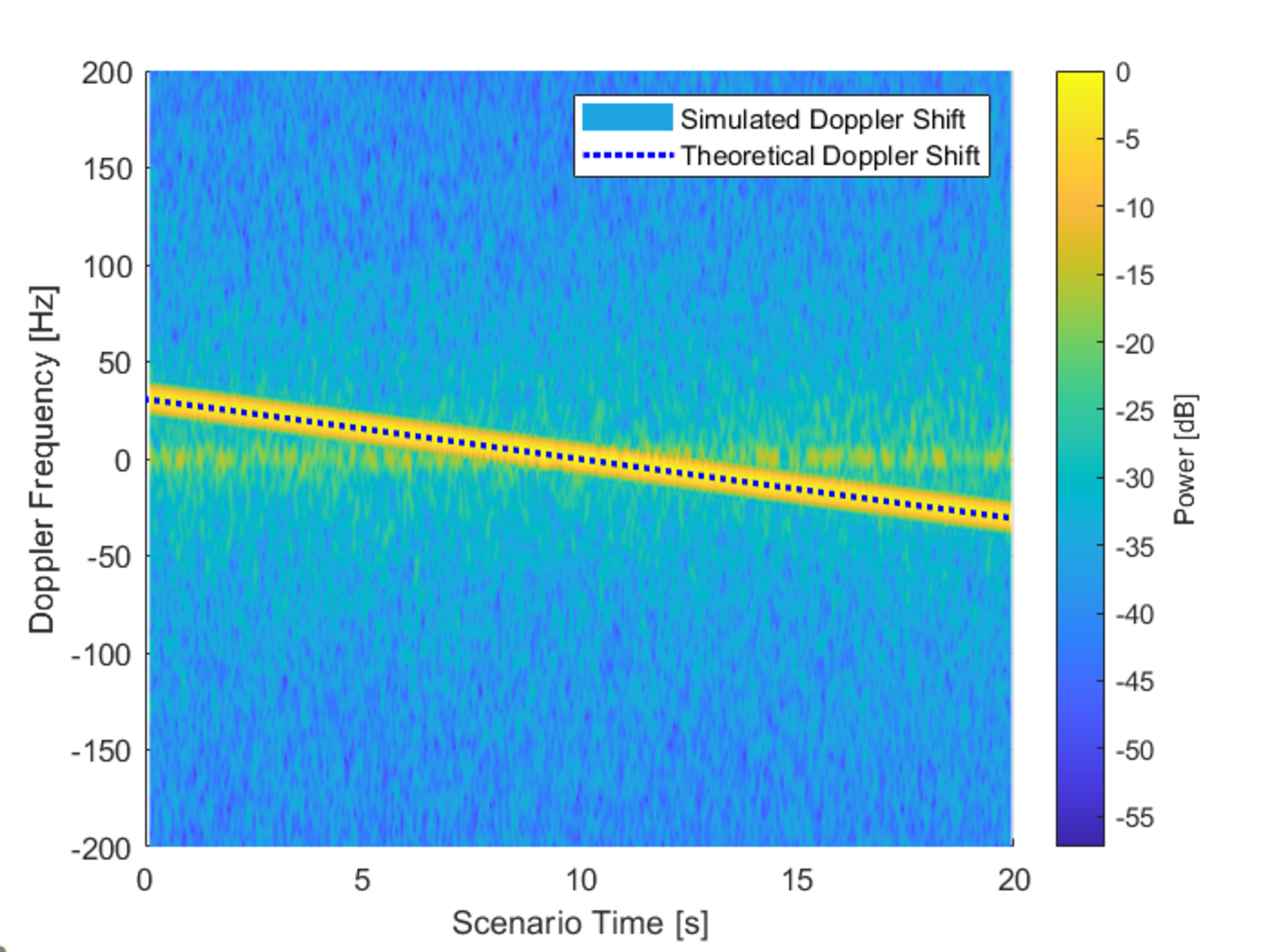}
        \caption{Simulated Doppler frequency shift.}
         \label{fig:simdoppler}
    \end{subfigure}
    \hfill
    \begin{subfigure}{0.48\textwidth}
        \centering
        \includegraphics[width=0.8\textwidth]{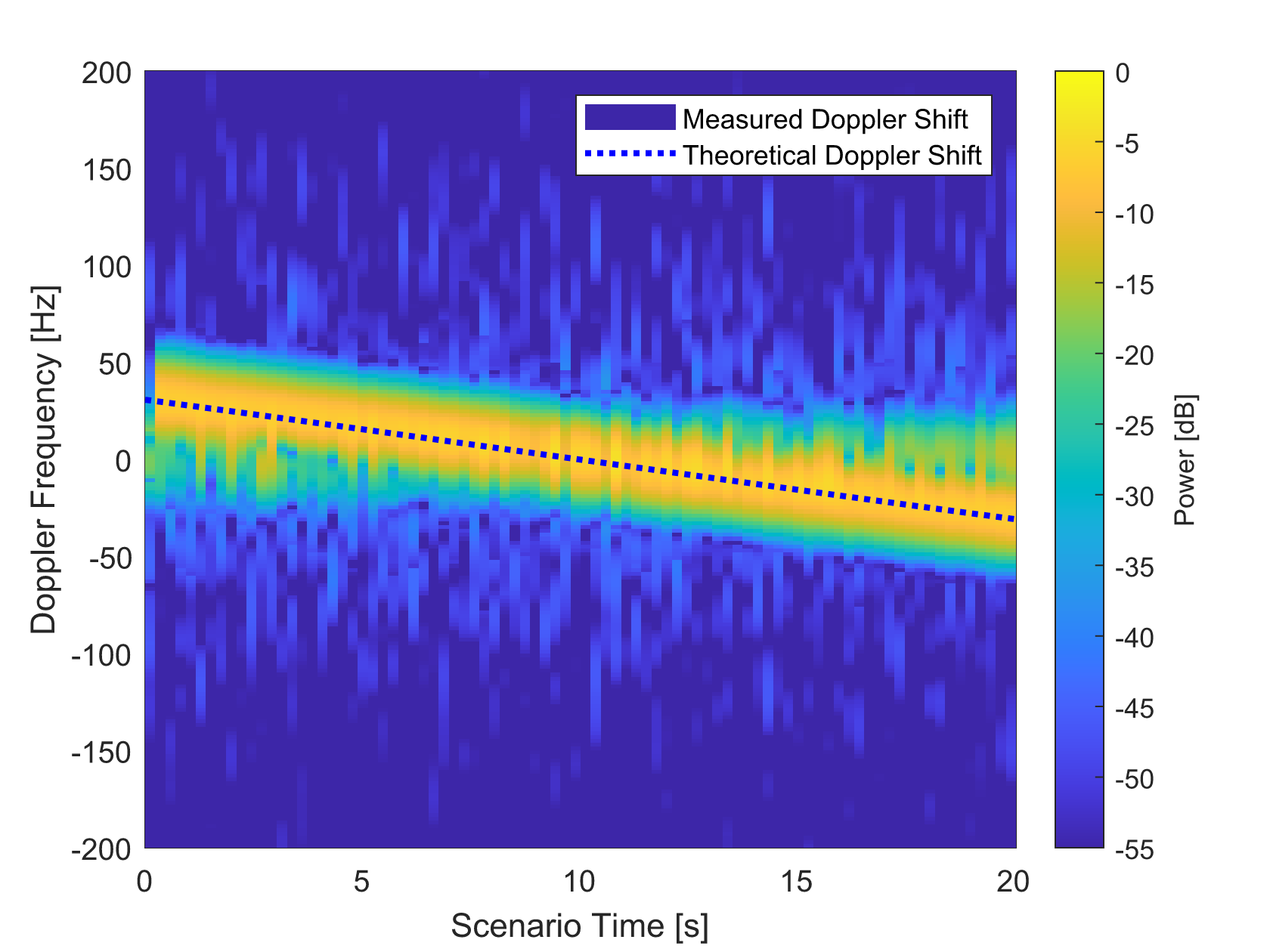}
        \caption{Measured Doppler frequency shift.}
         \label{fig:measdoppler}
    \end{subfigure}
    \caption{Doppler frequency shift as a function of scenario time along the target trajectory.}
    \label{fig:doppler}
\end{figure}

The analysis of the Doppler shift is shown in Fig. \ref{fig:doppler}. As the object approaches the LoS, the Doppler shift decreases to zero, and becomes negative once the object moves away. The simulated, theoretical, and measured Doppler profiles show good agreement, validating the accuracy of the scenario and the testbed implementation.

The measured Doppler spread in Fig. \ref{fig:measdoppler} is wider than the simulated and theoretical Doppler profiles due to several factors related to the measurement and signal processing chain. Since the Doppler profile is obtained using the spectrum analyzer, the finite time-window and frequency resolution of the FFT introduce spectral broadening and leakage effects, resulting in a widened Doppler response.  The finite number of delay taps used in the channel emulator also limits the resolution of the channel representation. Finally, the inclusion of scattering clusters in the channel model leads to multiple Doppler components, which further increases the overall Doppler spread compared to the theoretical single-path model.
Importantly, despite this spreading, the target trajectory can still be reliably detected and tracked over time. The dominant Doppler signature remains consistent with the expected bistatic geometry, demonstrating that the testbed is capable of capturing the key sensing characteristics required for target detection.

\begin{figure}[h]
    \centering
    \includegraphics[width=0.8\columnwidth]{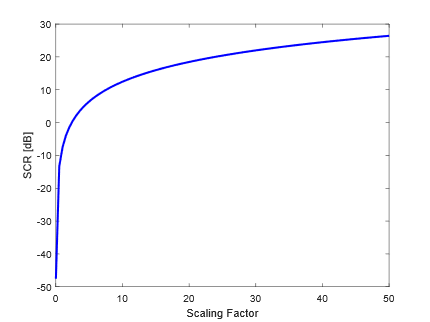}
    \caption{SCR as a function of target reflectivity to analyze target visibility.}
  \label{fig:visibility}
\end{figure}

The SCR shown in Fig. \ref{fig:visibility} characterizes the improvement in target visibility as a function of increasing target reflectivity. This relationship provides insight into the target's detectability under varying signal conditions, particularly in the presence of environmental clutter. As the reflectivity of the target increases, a corresponding improvement in SCR is expected, indicating enhanced target distinguishability. This analysis helps assess the testbed's sensitivity and its ability to reliably detect and track targets under different propagation conditions.

\section{Conclusions and Future Work}
 The results demonstrate that the proposed testbed can accurately reproduce both delay and Doppler characteristics of a moving target. The measured responses show good agreement with theoretical and simulated results, while still capturing realistic implementation effects. Despite the observed spreading, the scaled target remains clearly detectable and trackable, confirming the testbed’s effectiveness for ISAC sensing evaluation. Several directions for future work have been identified. First, the current point-target model can be extended to incorporate point-cloud or radar cross-section (RCS) representations for more realistic scattering behavior. The channel model can also be refined to better capture real-world propagation effects, or replaced by ray-tracing approaches, though computational efficiency remains a key challenge. The testbed is intended for evaluating object localization algorithms based on delay and Doppler estimates. Current limitations include restricted base-station separation and the lack of active antenna arrays. Future extensions will consider additional base stations, targets, and antenna configurations, including polarization. Moreover, the testbed will be extended to include real-world laboratory measurements using communication hardware, transitioning from VNA- and spectrum-analyzer-based measurements to base stations, while retaining the channel emulator for controlled and repeatable evaluation. Finally, extending the testbed to FR3 (7–15 GHz) will enable assessment of ISAC performance at higher frequencies with finer delay and Doppler resolution, as suggested in \cite{taghavi_monostaticisac_6GHz}.

\end{document}